\PassOptionsToPackage{numbers,sort&compress}{natbib}
\documentclass[aps,prx,twocolumn,showpacs,psfig,superscriptaddress]{revtex4-1}

\usepackage{times}
\usepackage{graphicx}
\usepackage{float}
\usepackage{latexsym,amsmath,amssymb,bm,euscript}
\usepackage{color}
\usepackage{subfigure}
\usepackage{epstopdf}
\usepackage[hidelinks]{hyperref}
\usepackage{soul}
\usepackage[normalem]{ulem}
\usepackage{mathrsfs}
\usepackage{amsmath}
\usepackage{lettrine}
\usepackage{bbding}
\usepackage{xspace}
\usepackage{textcomp}
\usepackage{textcase}
\usepackage{setspace}

\usepackage{threeparttable} 
\usepackage{multirow}
\usepackage{adjustbox}

\def\muSR{$\mu$SR\xspace}
\def\RNSO{Rb$_2$Ni(SeO$_3$)$_2$\xspace}
\def\KNSO{K$_2$Ni(SeO$_3$)$_2$\xspace}
\def\Niion{Ni$^{2+}$\xspace}
\def\NiOs{NiO$_6$\xspace}

\makeatletter

\newcommand{\SaveAuthorBlock}{%
  \@author@finish
  \global\let\saved@AAC\@AAC@list
  \global\let\saved@AFF\@AFF@list
  \global\let\saved@AFG\@AFG@list
}

\newcommand{\RepeatAuthorBlock}{%
  \begingroup
  \begin{NoHyper}
    \let\@AAC@list\saved@AAC
    \let\@AFF@list\saved@AFF
    \let\@AFG@list\saved@AFG
    \let\@FMN@list\@empty

    \def\@mpfn{mpfootnote}%
    \def\thempfn{\thempfootnote}%
    \c@mpfootnote\z@
    \let\@makefnmark\frontmatter@makefnmark
    \frontmatter@setup

    \long\def\frontmatter@footnotetext##1{%
      \par\begingroup
        \footnotesize
        \noindent\frontmatter@makefnmark\ ##1\par
      \endgroup
    }%
    \let\frontmatter@footnote@produce
        \frontmatter@footnote@produce@footnote

    \frontmatter@author@produce@script
  \end{NoHyper}
  \endgroup
}

\makeatother

\begin{document}

\title{Two-Dimensional Magnetic Order with Vanishing Interlayer Coherence in a Spin-1 Triangular-Lattice Antiferromagnet}

\author{Shanfeng Zhang}
\thanks{These authors contributed equally to this work.}
\affiliation{School of Physics, Beihang University, Beijing 100191, China}

\author{Cheng Su}
\thanks{These authors contributed equally to this work.}
\affiliation{School of Physics, Beihang University, Beijing 100191, China}

\author{Jianxin Gao}
\thanks{These authors contributed equally to this work.}
\affiliation{Peng Huanwu Collaborative Center for Research and Education, Beihang University, Beijing 100191, China}
\affiliation{Institute of Theoretical Physics, Chinese Academy of Sciences, Beijing 100190, China}

\author{Jianglong Zhang}
\affiliation{State Key Laboratory of Quantum Functional Materials, School of Physical Science and Technology, ShanghaiTech University, Shanghai 201210, China}
\affiliation{ShanghaiTech Laboratory for Topological Physics, ShanghaiTech University, Shanghai 201210, China}

\author{Tengfei Peng}
\affiliation{School of Physics, Beihang University, Beijing 100191, China}

\author{Eric Ressouche}
\affiliation{Univ. Grenoble Alpes, CEA, IRIG, MEM, MDN, 38000 Grenoble, France}

\author{Karin Schmalzl}
\affiliation{Jülich Centre for Neutron Science at Institut Laue-Langevin (ILL), 
    Forschungszentrum Jülich GmbH, Grenoble Cedex 9, France}

\author{Feiran Shen}
\affiliation{Spallation Neutron Source Science Center, Dongguan 523803, China}

\author{Lunhua He}
\affiliation{Spallation Neutron Source Science Center, Dongguan 523803, China}

\author{Thomas J. Hicken}
\affiliation{PSI Center for Neutron and Muon Sciences, Paul Scherrer Institut, Villigen PSI, Switzerland}

\author{Hubertus Luetkens}
\affiliation{PSI Center for Neutron and Muon Sciences, Paul Scherrer Institut, Villigen PSI, Switzerland}

\author{Hao Deng}
\email{denghao@shanghaitech.edu.cn}
\affiliation{State Key Laboratory of Quantum Functional Materials, School of Physical Science and Technology, ShanghaiTech University, Shanghai 201210, China}
\affiliation{ShanghaiTech Laboratory for Topological Physics, ShanghaiTech University, Shanghai 201210, China}

\author{Wei Li}
\email{w.li@itp.ac.cn}
\affiliation{Institute of Theoretical Physics, Chinese Academy of Sciences, Beijing 100190, China}
\affiliation{Peng Huanwu Collaborative Center for Research and Education, Beihang University, Beijing 100191, China}

\author{Wentao Jin}
\email{wtjin@buaa.edu.cn}
\affiliation{School of Physics, Beihang University, Beijing 100191, China}

\begin{abstract} 
\end{abstract}
\date{\today}
\SaveAuthorBlock
\maketitle

\noindent{\bf{Abstract}}\\
The dimensionality of magnetic order plays a crucial role in determining the collective behavior of frustrated magnets.
Here we report a spin-1 triangular-lattice antiferromagnet, \RNSO, that realizes an unusual two-dimensional (2D) magnetic state with well-developed spin order within individual layers but vanishing interlayer coherence.
Thermodynamic measurements reveal the development of short-range spin correlations below 7~K, followed by an antiferromagnetic (AFM) transition at $T_\mathrm{N}=6.2$~K. 
Muon spin relaxation ($\mu$SR) experiments independently support this separation of temperature scales, revealing the development of spontaneous quasi-static internal fields below $T_\mathrm{N}$ and magnetic correlations above the ordering transition. 
Single-crystal neutron diffraction reveals three-sublattice AFM order within the $ab$ plane, characterized by a propagation vector $\mathbf{k}=(1/3,1/3,0)$, but only diffuse magnetic scattering along the $c$ axis. 
Conventional three-dimensional (3D) magnetic structure models fail to reproduce the neutron powder diffraction data, which are instead well described by a layer-disordered $120^\circ$ magnetic structure with uncorrelated interlayer stacking.  These results establish \RNSO as a model platform for exploring the interplay between geometric frustration, magnetic dimensionality, and long-range order in spin-1 systems.
\\

\noindent{\bf{Introduction}}\\

The nature of magnetic ordering is governed by exchange interactions, magnetic anisotropy, and dimensionality.
Triangular-lattice antiferromagnets (TLAFs) represent a prototypical class of geometrically frustrated systems \cite{Ramirez1994,Collins1997-TLAFs}, where competing interactions can suppress conventional magnetic order and give rise to unconventional states, such as quantum spin liquids and spin supersolids \cite{Anderson1973,Balents2010,Broholm2020-QSL,WenJinsheng2019,Wang&Pollmann2009,Heidarian2010,Yamamoto2014}. While the classical nearest-neighbor Heisenberg model favors a 120° noncollinear ground state \cite{Kawamura1984}, quantum fluctuations and magnetic anisotropy can substantially modify the magnetic phase diagram \cite{Collins1997-TLAFs,Starykh_2015}. 

Co-based TLAFs, such as Na$_2$BaCo(PO$_4$)$_2$ and $A_2$Co(SeO$_3$)$_2$ ($A$ = K, Rb), have recently attracted significant attention as realizations of strongly anisotropic effective spin-1/2 systems arising from spin-orbit coupling \cite{zhongruidan2019,Li2020-NBCPO,Gao2022NBCP-NPJ,Xiangjunsen2024NBCPO,Gaoyuan2024DoubleMagnonRoton,SHENG2025100769,Zhongruidan2020KCSORCSO,Kim2025NC,Zhu2024PRL,Chentong2026,Cui2026RCSO,2025arXiv250906281S}. 
These materials exhibit a range of unconventional magnetic phenomena, including magnetization plateaus \cite{Li2020-NBCPO,Kim2025NC,Zhu2024PRL,2025arXiv250906281S}
, spin supersolid phases \cite{Gao2022NBCP-NPJ,Xiangjunsen2024NBCPO,Gaoyuan2024DoubleMagnonRoton,Zhu2024PRL,Chentong2026,Cui2026RCSO}, and excitation continua \cite{SHENG2025100769,Cui2026RCSO}, reflecting the combined effects of geometrical frustration and exchange anisotropy.
In contrast, Ni-based TLAFs provide access to the spin-1 regime, which is generally closer to the Heisenberg limit but remains comparatively less explored.
A representative example is  Na$_2$BaNi(PO$_4$)$_2$, which exhibits easy-axis magnetic anisotropy and a rich field-induced phase diagram featuring multiple quantum phase transitions, including a 1/3 magnetization plateau and unconventional states such as spin-nematic phases associated with the Bose–Einstein condensation of multi-magnon bound states \cite{Li&Huang2021,ShengJieming2025BECinNBNPO,shengjieming2025PRL}. 

\begin{figure*}[t]
	\includegraphics[width=17cm]{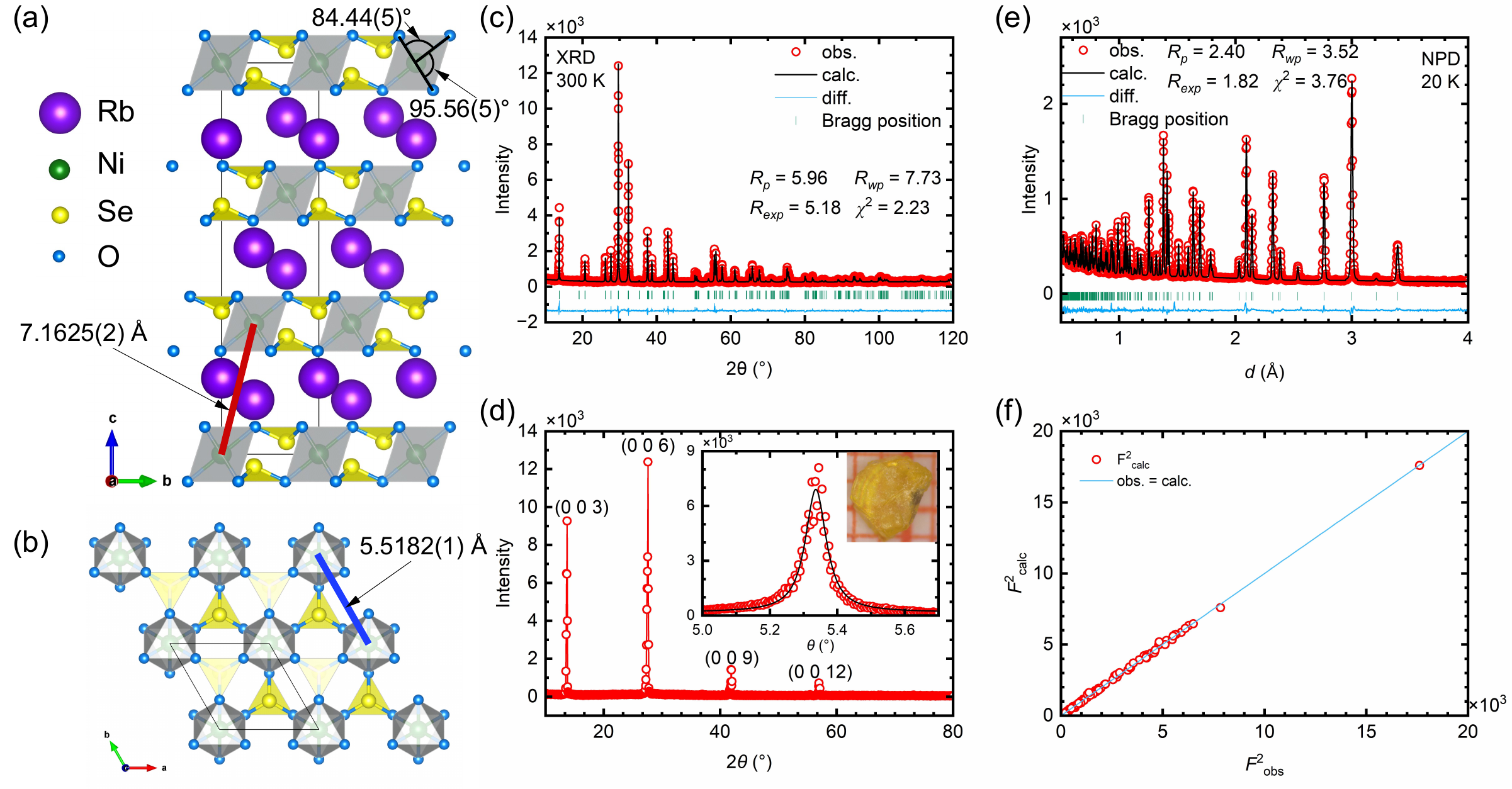}
	\renewcommand{\figurename}{\textbf{Fig.}}
	\caption{\textbf{Crystal structure and diffraction characterizations of \RNSO.}
		(a,b) Crystal structure viewed along the $a$ axis (a) and $c$ axis (b), showing the layered arrangement of NiO$_6$ octahedra (gray) and SeO$_3$ trigonal pyramids (yellow). 
        The intralayer (blue) and interlayer (red) Ni-Ni distances and two distinct O--Ni--O bond angles are indicated.
        (c) Powder XRD pattern at 300~K with Rietveld refinement. 
        (d) Single-crystal X-ray $\theta$--$2\theta$ scan at room temperature,  showing (00$l$) reflections. 
        The inset shows the  rocking curve of the (003) reflection and an image of a representative single crystal. 
        (e) Rietveld refinement of powder neutron diffraction data collected at 20~K. 
        In (c) and (e), red circles represent the observed intensities, black lines the calculated profiles, blue lines the differences, and green ticks the Bragg reflection positions.
        (f) Comparison of observed and calculated nuclear Bragg reflection intensities from single-crystal neutron diffraction at 1.5~K.
	}
	\label{Fig:Stru}
\end{figure*}

In layered TLAFs, the balance between intralayer magnetic correlations and interlayer coupling is particularly important for establishing magnetic order and interlayer coherence \cite{Li2020bi-quadratic,Ghannadzadeh2017}. Among Ni-based TLAFs, layered nickel selenites have attracted particular interest for their diverse magnetic properties and structural configurations.
The bilayer compounds K$_2$Ni$_2$(SeO$_3$)$_3$ and Rb$_2$Ni$_2$(SeO$_3$)$_3$, featuring multiple inequivalent Ni sites and complex exchange pathways, exhibit rich field-induced magnetic phases including magnetization plateaus and possible spin supersolid states  \cite{Li2024KNSO223,Yuelei2024KNSO223,LiZ2025RNSO223&KCSO223,Chen2026RNSO223NMR}. 
In contrast, the single-layer compound \KNSO provides a simpler realization of the spin-1 TLAF. 
It undergoes an AFM transition near $T_\mathrm{N} \sim\text{ }7 \text{ }\mathrm{K}$ \cite{LiZhengrong2023KNSO212}, while neutron scattering reveals pronounced quasi-2D magnetic correlations \cite{Kim2026KNSO212INS}.
Chemical substitution on the alkali-metal site offers a route to tune the interlayer spacing and coupling. 
In particular, replacing K$^+$ with the larger Rb$^+$ ion is expected to expand the lattice along the $c$ axis and potentially weaken the interlayer coupling, driving the system closer to the 2D limit.

In this work, we report the synthesis and comprehensive investigation of \RNSO, a spin-1 TLAF with weak easy-plane anisotropy, placing it close to the Heisenberg limit. 
Thermodynamic and muon spin relaxation measurements reveal the development of short-range magnetic correlations below $T_{\mathrm{h,1}}\approx 7$~K, preceding the AFM transition at $T_\mathrm{N}=6.2$~K. 
Combined single-crystal and powder neutron diffraction measurements reveal a pronounced anisotropy in magnetic correlations, characterized by three-sublattice magnetic order within the $ab$ plane but strongly suppressed correlations along the $c$ axis. 
This 2D magnetic behavior is further supported by the successful description of the powder diffraction data using a layer-disordered $120^\circ$ magnetic structure, in which individual triangular layers retain their in-plane spin configuration without coherent stacking along the $c$ axis.
Our findings highlight the possibility of realizing unconventional magnetic dimensionality in structurally 3D frustrated magnets. \\

\noindent{\bf{Results}}

\noindent{\bf{Crystal Structure}}

Combined X-ray and neutron diffraction measurements establish that \RNSO is isostructural with \KNSO, crystallizing in the trigonal space group $R\bar{3}m$ (No. 166), as shown in Fig.~\ref{Fig:Stru}.
Rietveld refinement of the powder XRD data shown in Fig.~\ref{Fig:Stru}(c) yields lattice parameters of $a$ = $b$ = 5.5333(1)~\AA{} and $c$ = 19.3614(3)~\AA{} at 300~K, larger than those of \KNSO ($a$ = 5.4873~\AA{}, $c$ = 18.4717~\AA{}) \cite{LiZhengrong2023KNSO212}, with a more pronounced expansion along the $c$ axis (4.8\%) than within the $ab$ plane (0.8\%), consistent with the larger ionic radius of Rb$^+$ relative to K$^+$. 
An X-ray $\theta-2\theta$ scan on a single-crystal sample reveals a series of $(00l)$ reflections, and the rocking-curve scan of the $(003)$ reflection exhibits a full width at half maximum (FWHM) of 0.075(1)$^\circ$ [Fig.~\ref{Fig:Stru}(d)]. The narrow peak width, together with the sharp Laue diffraction spots (Fig.~\ref{Fig:S1} in the Supplementary Materials (SM)), confirm high crystalline quality of the as-grown crystals.

Neutron diffraction measurements on powder samples at 20~K [Fig.~\ref{Fig:Stru}(e)] and a single-crystal sample at 1.5~K [Fig.~\ref{Fig:Stru}(f)] confirm that the trigonal $R\bar{3}m$ structure is preserved down to low temperatures, with no evidence of a structural phase transition down to 1.5~K.
The crystal structure at 20~K, refined from neutron powder diffraction (NPD) data, is shown in Fig.~\ref{Fig:Stru}(a,b). The \Niion ions form an ideal 2D triangular lattice in the $ab$ plane, with the layers stacked in an ABC sequence along the $c$ axis. 
Each \Niion ion is octahedrally coordinated by six oxygen atoms, forming slightly distorted \NiOs octahedra with $\text{O--Ni--O}$ bond angles of 84.44(5)$^{\circ}$ and 95.56(5)$^{\circ}$, respectively. 
The nearest-neighbor $\text{Ni--Ni}$ distances are 5.5182(1)~\AA{} within the layers and 7.1625(2)~\AA{} between adjacent layers, highlighting the pronounced 2D character of the crystal structure. 
This structural anisotropy may favor the suppression of interlayer magnetic interactions and hence quasi-2D magnetism. 
Within each layer, Se$^{4+}$ ions connect three neighboring \NiOs octahedra to form SeO$_3$ trigonal pyramids, providing the superexchange pathways within the triangular lattice.

\begin{figure}[t]
	\includegraphics[width=9cm]{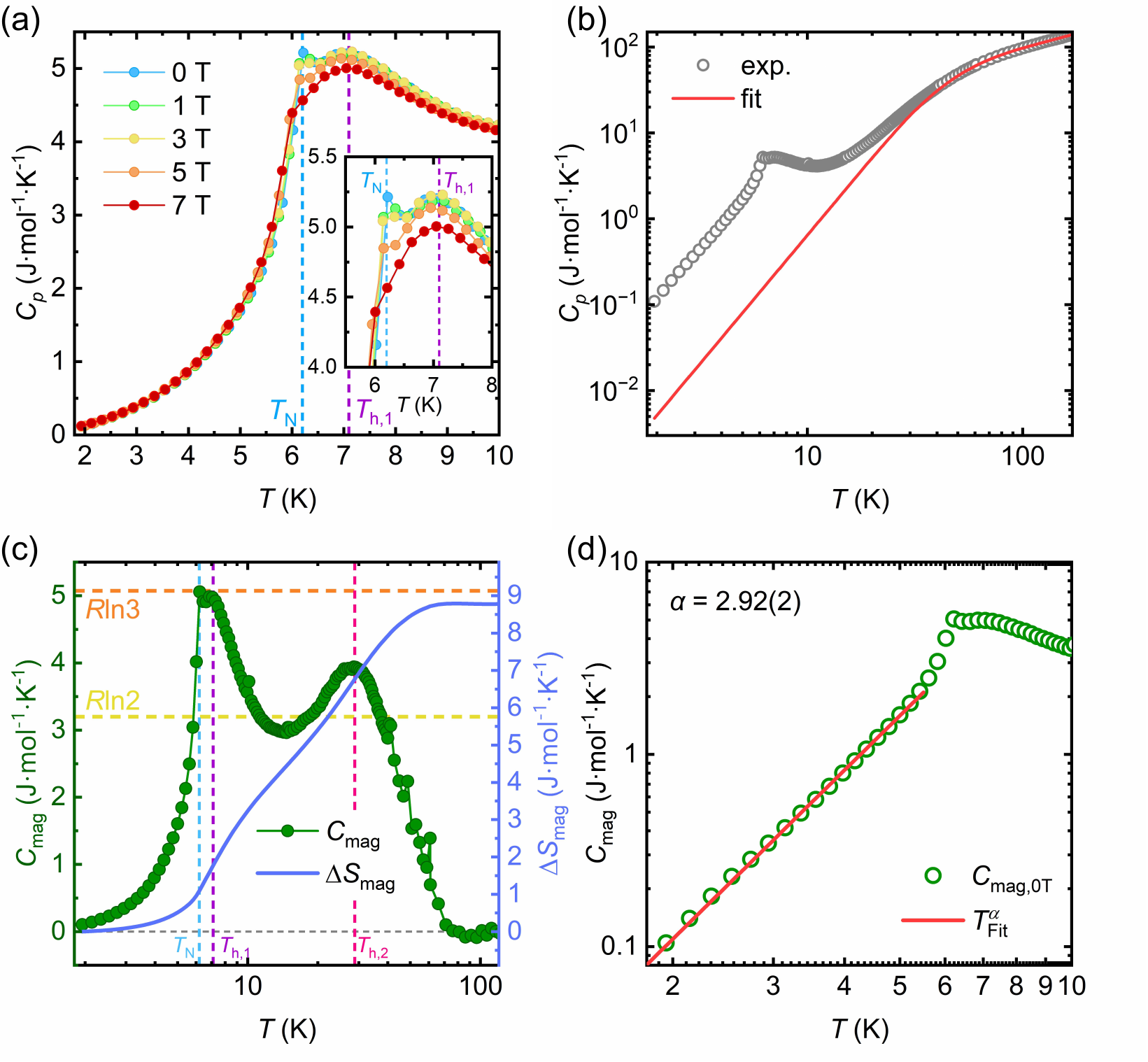}
	\renewcommand{\figurename}{\textbf{Fig.}}
	\caption{\textbf{Specific heat and magnetic entropy of \RNSO.}
		(a) Temperature dependence of the specific heat ($C_p$) measured under magnetic fields of 0, 1, 3, 5 and 7~T applied along the $c$ axis. The inset highlights the anomalies near $T\rm_N$.
        (b) Zero-field specific heat (open circles) and the fitted phonon contribution (red line) obtained using a two-component Debye model.
        (c) Magnetic specific heat $C\rm_{mag}$ (filled circles) and magnetic entropy $S\rm_{mag}$ (blue line), plotted against temperature on a logarithmic scale. The dashed horizontal lines indicate $R\ln 2$ and $R\ln 3$, respectively.
        (d) Low-temperature zero-field magnetic specific heat (open circles) and a power-law fit $C_{\mathrm{mag}}\propto T^\alpha$ (red line), yielding $\alpha=2.92(2)$. 
	}
	\label{Fig:HC}
\end{figure}

\noindent{\bf{Specific heat and magnetic correlations}}

As shown in Fig.~\ref{Fig:HC}(a), the specific heat of single-crystal \RNSO exhibits two distinct anomalies: a sharp $\lambda$-shaped peak at $T_\mathrm{N}$ = 6.2~K and a broad hump centered around $T_{\mathrm{h,1}}$ = 7.1~K. 
The sharp peak signals a magnetic phase transition, whereas the broad hump is consistent with the development of short-range spin correlations above $T_{\mathrm{N}}$. 
Similar broad thermodynamic anomalies associated with short-range correlations have been reported in other TLAFs, including Cs$_2$CuCl$_4$ and PdCrO$_2$ \cite{TokiwaY2006,TakatsuHiroshi2009}.

In contrast, the isostructural compound \KNSO exhibits a single $\lambda$-type anomaly near $T_{\mathrm{N}}$  $\sim$  7~K \cite{LiZhengrong2023KNSO212}. The additional broad hump in \RNSO suggests that substantial magnetic correlations develop above the transition temperature. The lower $T_{\mathrm{N}}$ of \RNSO may be related to the lattice expansion induced by Rb substitution, particularly along the $c$ axis, which could modify the interlayer magnetic coupling. 
The two anomalies also respond differently to a magnetic field applied along the $c$ axis.
As shown in Fig.~\ref{Fig:HC}(a),
the sharp $\lambda$ peak is progressively suppressed and becomes indistinguishable at 7~T, whereas the broad hump remains nearly unaffected. This contrasting field dependence further supports their association with the magnetic transition and short-range spin correlations, respectively.

To isolate the magnetic contribution, the phonon specific heat ($C_{\mathrm{ph}}$) was modeled using a two-component Debye model \cite{SuCheng2023,PengTengfei2026},
$$
C_{\mathrm{ph}} = 9R\sum_{i=1}^{2}c_i\left(\frac{T}{\Theta_{\mathrm{D},i}}\right)^3\int_{0}^{\Theta_{\mathrm{D},i}/T}\frac{x^4 e^x}{(e^x - 1)^2}\mathrm{d}x,
$$
where the weights satisfy $c_1 + c_2$ = 11, corresponding to the number of atoms per formula unit. 
Fitting the data between 70 and 170~K [Fig.~\ref{Fig:HC}(b)] yields $c_1$ = 6.280~$\pm$~0.037, $c_2$ = 4.720~$\pm$~0.037, $\Theta_{\mathrm{D},1}$ = 1134.20~$\pm$~8.61~K, and $\Theta_{\mathrm{D},2}$ = 243.98~$\pm$~2.19~K. 
The fitted weights $c_1$ and $c_2$ are close to the numbers of light (O) and heavy (Rb, Ni, Se) atoms per formula unit, as expected from their higher (larger $\Theta_{\mathrm{D},1}$) and lower (smaller $\Theta_{\mathrm{D},2}$) vibrational frequencies, respectively.
Subtracting the fitted phonon contribution yields the magnetic specific heat $C_{\mathrm{mag}}$, from which the magnetic entropy ($S_{\mathrm{mag}}$) is obtained by integrating $C_{\mathrm{mag}}/T$. As shown in Fig.~\ref{Fig:HC}(c), the recovered magnetic entropy reaches 97.6~$\pm$~6.3\% of $R \ln 3$ at 100~K, close to the expected value for an $S$ = 1 system. Notably, the magnetic specific heat exhibits a broad peak near $T_\mathrm{h,2} \sim$ 28~K, accompanied by a change in the slope of $S_{\mathrm{mag}}(T)$ around $R\ln 2$. This feature may be associated with the splitting of the $S=1$ spin manifold by single-ion anisotropy, which can introduce an additional energy scale and lead to a partial release of  the magnetic entropy at intermediate temperatures. 
Below $T_\mathrm{N}$, the zero-field magnetic specific heat follows a power-law dependence [Fig.~\ref{Fig:HC}(d)], $C_{\mathrm{mag}}\propto T^\alpha$ ($\alpha=2.92(2)$), suggesting the presence of low-energy, nearly gapless magnetic excitations.
This nearly cubic temperature dependence does not necessarily imply 3D magnetic order, as the dimensionality of low-energy excitations need not directly reflect that of static magnetic correlations, as further revealed by the neutron diffraction measurements presented below.

\noindent{\bf{DC magnetic susceptibility and magnetization}}

\begin{figure*}[t]
	\includegraphics[width=17cm]{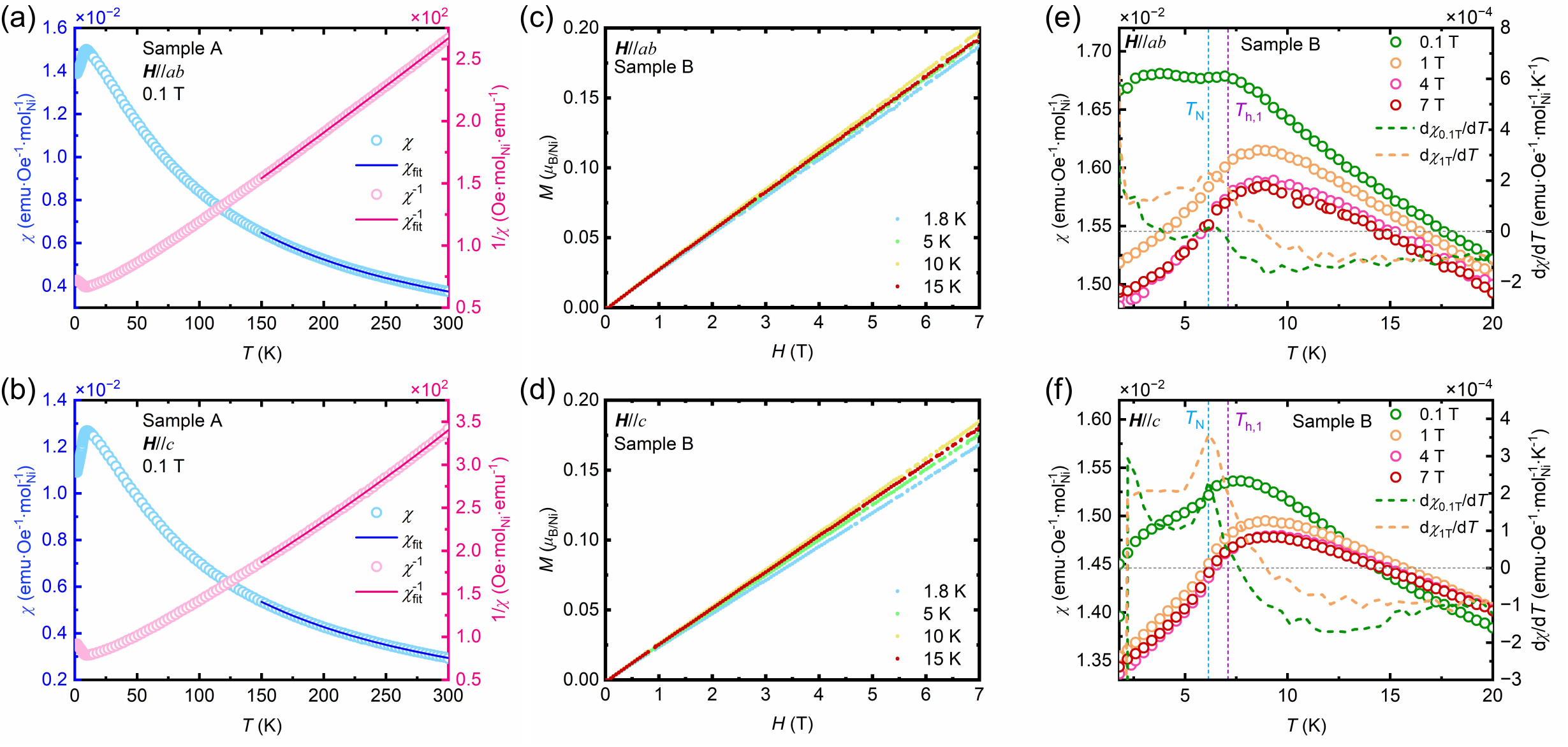}
	\renewcommand{\figurename}{\textbf{Fig.}}
	\caption{\textbf{Magnetic properties of \RNSO.}
        (a,b) Zero-field-cooled (ZFC) DC magnetic susceptibility of Sample A measured under a magnetic field of 0.1~T applied parallel to the $ab$ plane (a) and the $c$ axis (b), respectively. The solid lines represent Curie--Weiss fits in the paramagnetic regime. The right axes show the inverse susceptibility and corresponding Curie--Weiss fits. (c,d) Isothermal magnetization curves of Sample B measured at 1.8, 5, 10, and 15~K with the magnetic field applied parallel to the $ab$ plane (c) and the $c$ axis (d), respectively.
        (e,f) Temperature-dependent magnetic susceptibility of Sample B measured under fields of 0.1, 1, 4, and 7~T applied parallel to the $ab$ plane (e) and the $c$ axis (f), respectively. The dashed lines represent the temperature derivatives of the susceptibility measured at 0.1 and 1~T. The vertical dashed lines indicate $T_\mathrm{N}$ and $T_{\mathrm{h,1}}$.
	}  
	\label{Fig:MPMS}
\end{figure*}

To further elucidate the magnetic behavior associated with the characteristic temperatures identified in the heat-capacity measurements, we investigated the DC magnetic susceptibility ($\chi$) and magnetization of \RNSO. 
The temperature-dependent susceptibility in the paramagnetic regime (150\text{ -- }300~K) was fitted using the Curie--Weiss law [Fig.~\ref{Fig:MPMS}(a,b)]:
$$
\chi = \chi_{0} + \frac{C}{T-\Theta_{\mathrm{CW}}},
$$
where $\chi_{0}$ represents the temperature-independent contribution. The fits yield effective magnetic moments of $\mu_{\mathrm{eff},ab}$ = 3.46(2) $\mu_{\mathrm{B}}$ and $\mu_{\mathrm{eff},c}$ = 3.43(2) $\mu_{\mathrm{B}}$, respectively.
These values are slightly higher than the spin-only value of 2.83 $\mu_\mathbf{B}$ expected for an $S=1$ system, suggesting that the orbital angular momentum is not fully quenched.
The relatively small difference between the two values suggests a nearly isotropic paramagnetic response. The corresponding Weiss temperatures are $\Theta_{\mathrm{CW},ab}$ = $-$70.7(1)~K and $\Theta_{\mathrm{CW},c}$ = $-$86.2(2)~K, indicating dominant AFM interactions. The resulting frustration parameters, $f_{ab}=|\Theta_{\mathrm{CW},ab}|/T_{\mathrm{N}}=11.4(1)$ and $f_c=|\Theta_{\mathrm{CW},c}|/T_{\mathrm{N}}=13.9(1)$, are relatively large, suggesting substantial suppression of magnetic ordering relative to the dominant exchange energy scale. 

Consistent with the nearly isotropic paramagnetic response, the isothermal magnetization curves [Fig.~\ref{Fig:MPMS}(c,d)] exhibit only weak magnetic anisotropy with a slight easy-plane character. 
Moreover, the curves measured at 1.8, 5, 10, and 15~K show only modest temperature dependence across $T_\mathrm{N}$, indicating a relatively weak signature of the magnetic transition in the isothermal magnetization.
The magnetization remains well below the expected saturation value up to 7~T, further underscoring the strength of the AFM interactions.

The DC magnetic susceptibility exhibits a broad maximum around 7 -- 8~K [Fig.~\ref{Fig:MPMS}(e,f)], consistent with the hump around $T_{\mathrm{h,1}}$ = 7.1~K observed in the specific heat and indicative of the development of short-range spin correlations. In contrast, the anomaly associated with the magnetic transition at $T_{\mathrm{N}}$ = 6.2~K is much less pronounced in $\chi(T)$. For $H \parallel c$, $\chi(T)$ measured at 0.1~T exhibits a clear downturn near 6~K, whereas  a weak dip is observed for $H \parallel ab$ in the same temperature range. These features become more evident in the temperature derivative $\mathrm{d}\chi/\mathrm{d}T$, which exhibits pronounced peaks around 6~K at low fields (0.1~T and 1~T), providing further evidence for the magnetic transition. Notably, for $H \parallel c$, the anomaly around $T_{\mathrm{N}}$ is progressively suppressed with increasing magnetic field and becomes indistinguishable at high fields. This behavior is consistent with the suppression of the $\lambda$-shaped anomaly in the specific heat under the same field direction, further corroborating the magnetic origin of the transition.

\begin{figure*}[t]
	\includegraphics[width=17cm]{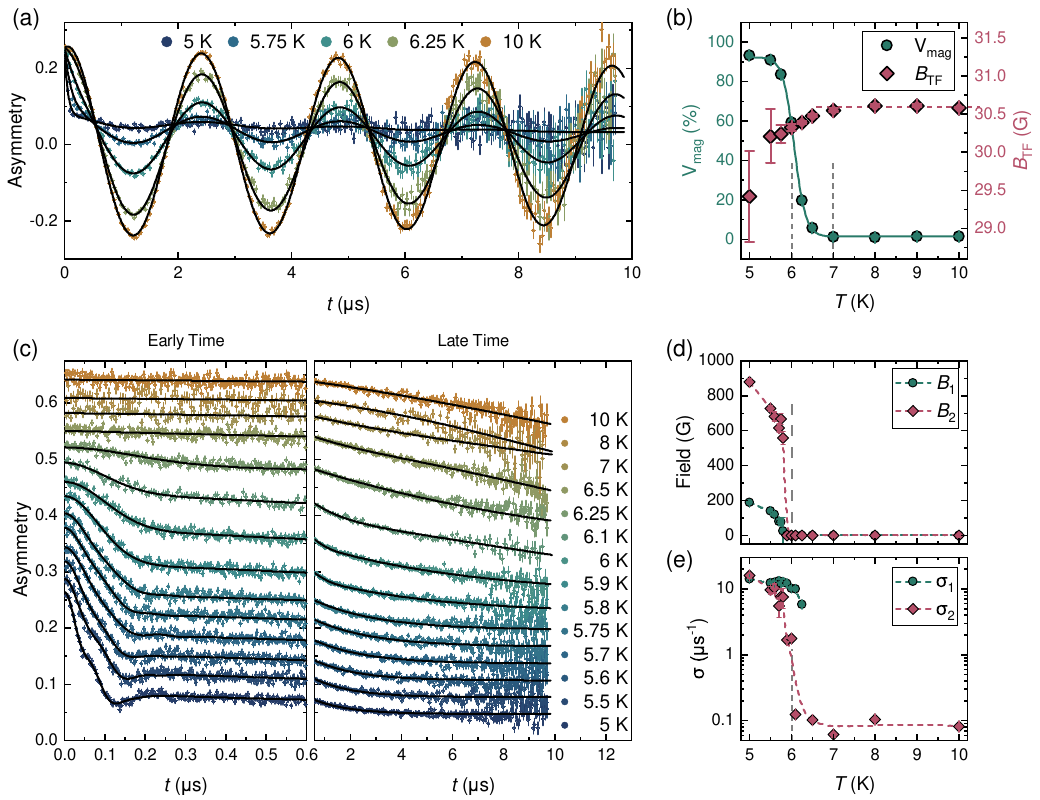}
	\renewcommand{\figurename}{\textbf{Fig.}}
	\caption{\textbf{\muSR results of \RNSO.}
		(a) Representative weak-transverse-field (wTF) \muSR spectra measured at selected temperatures under an applied field of 30~G. 
        The oscillation amplitude decreases upon cooling through the magnetic transition. 
        (b) Temperature dependence of the extracted magnetic volume fraction $V\rm_{mag}$ and the effective transverse field $B\rm_{TF}$. The solid line represents a fit of $V\rm_{mag}$$(T)$ using the function, 
        $V_{\mathrm{mag}}(T)=A/[1+\exp((T-T_s)/\sigma)]+V_0$, where $T_s$ denotes the midpoint temperature of the magnetic volume fraction increase, yielding $T{\rm _s}$ = 6.07(1)~K.
        (c) Representative zero-field (ZF) \muSR spectra measured at different temperatures, displayed in early-time and late-time windows. The spectra are vertically offset by 0.03 for clarity. 
        (d,e) Temperature dependence of the fitted local magnetic fields $B_1$ and $B_2$ (d), and the corresponding damping rates $\sigma_1$ and $\sigma_2$ (e), obtained from the ZF $\mu$SR analysis.
	}
	\label{Fig:muSR}
\end{figure*}

\noindent{\bf{Muon spin relaxation}}

To clarify the magnetic nature of the thermodynamic anomalies, we performed \muSR measurements, which reveal the development of magnetic correlations above $T_\mathrm{N}$ and the onset of quasi-static magnetism near 6~K.
Fig.~\ref{Fig:muSR}(a) shows representative spectra measured between 5 and 10~K in a weak transverse field (wTF) of 30~G.
This weak field produces resolvable muon precession and is expected to have a negligible effect on the electronic magnetic state, given the much larger characteristic interaction scale of \RNSO.
At 10~K, the asymmetry exhibits a nearly cosine oscillation with a frequency of approximately 0.41 MHz, consistent with muon precession predominantly in the applied field.

Upon cooling, the oscillation amplitude decreases sharply around 6~K, accompanied by a rapid early-time depolarization, indicating the development of internal magnetic fields [Fig.~\ref{Fig:muSR}(a)]. 
These wTF spectra were fitted using
\begin{equation}
\begin{aligned}
P(t)=A\left[
\alpha_1 e^{-\lambda_1 t}\cos\left(\gamma B_{\mathrm{TF}}t\right)
+\alpha_2 e^{-\lambda_2 t}
+\alpha_3 e^{-\lambda_3 t}
\right],
\end{aligned}
\end{equation}
where $A$ is the initial asymmetry, $\gamma$/2$\pi$ = 13.55~kHz/G is the muon gyromagnetic ratio, $B\rm_{TF}$ is the effective transverse field sensed by free-oscillating muons, and ${\lambda }_{i}$ and ${\alpha }_{i}$ are the depolarization rate and relative amplitudes of the three components, respectively.
The non-oscillating fraction can be used to estimate the magnetic volume fraction $V\rm_{mag}=1-{\alpha }_{1}$, whose temperature dependence is shown in Fig.~\ref{Fig:muSR}(b).
Upon cooling below $T\rm_{h,1}$ $\sim7$ K, $V\rm_{mag}$ starts to increase, accompanied by a deviation of $B\rm_{TF}$ from its high-temperature value. These changes suggest the development of magnetic correlations above $T\rm_N$.
Upon further cooling, $V\rm_{mag}$ increases rapidly and reaches approximately 50\% at approximately 6~K, close to $T\rm_N$ = 6.2~K, before saturating at lower temperatures. 

The magnetic state below $T\rm_N$ was further investigated using zero-field (ZF) \muSR measurements [Fig.~\ref{Fig:muSR}(c-e)]. 
At 5~K, the ZF spectrum exhibits damped oscillations at early times [Fig.~\ref{Fig:muSR}(c)], providing direct evidence for spontaneous quasi-static internal magnetic fields and confirming the onset of magnetic order below $T\rm_N$. 
The ZF spectra were analyzed using
\begin{equation}
\begin{aligned}
P(t) &= \sum_{i=1,2} A_i
\exp\left[-\frac{1}{2}(\sigma_i t)^2\right]
\cos\left(\gamma B_i t\right)\\
&\quad + A_3\exp\left(-\lambda t\right)
+ A_{\mathrm{bkg}},
\end{aligned}
\end{equation}
where $A_i$, $B_i$, and $\sigma_i$ represent the amplitudes, local magnetic fields, and Gaussian relaxation rates of the oscillatory components, respectively.
The exponential component describes the slow relaxation at late times associated with field fluctuations, while $A_{\mathrm{bkg}}$ accounts for the temperature-independent background. 
At 5~K, the fitted local fields are $B_1=187(3)$~G and $B_2=881(16)$~G. 
Upon warming, the oscillations progressively weaken, accompanied by reductions in both $B_{i}$ and ${\sigma }_{i}$ [Fig.~\ref{Fig:muSR}(d,e)], reflecting the suppression of the quasi-static internal fields associated with the melting of magnetic order, as the magnetic transition is approached.
The exponential relaxation rate at 5~K is $\lambda=0.71(3)$~$\mu$s$^{-1}$, indicating an additional slowly relaxing component that reflects magnetic fluctuations within the $\mu$SR time window. 
The approximately Gaussian relaxation at higher temperatures in Fig.~\ref{Fig:muSR}(c) may originate from the nuclear dipolar fields of $^{85}$Rb and $^{87}$Rb.

\begin{figure*}[t]
	\includegraphics[width=17cm]{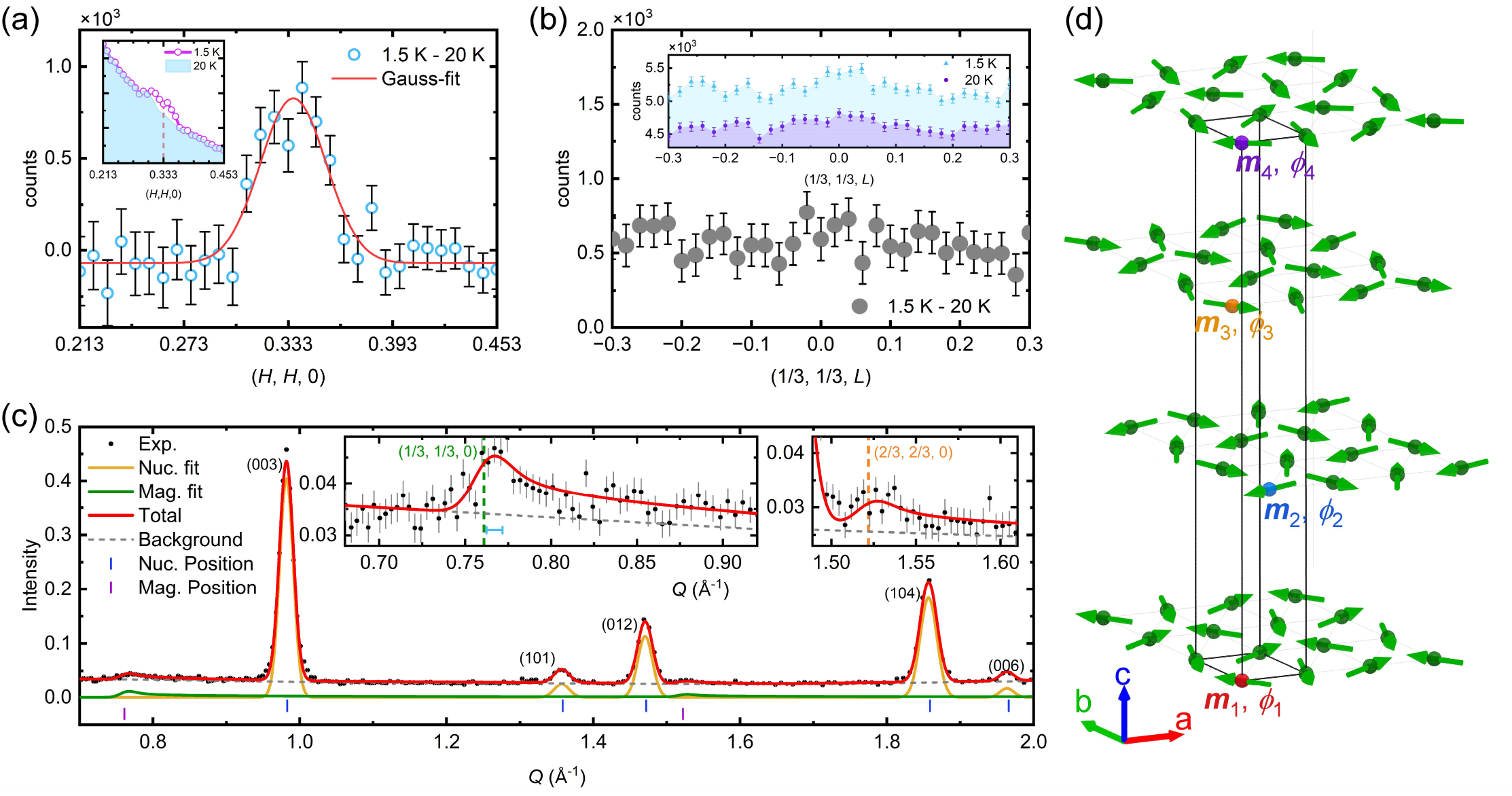}
	\renewcommand{\figurename}{\textbf{Fig.}}
	\caption{\textbf{Neutron diffraction results of \RNSO.}
		(a,b) Background-subtracted single-crystal neutron diffraction scans around the (1/3,1/3,0)  magnetic reflection at 1.5~K, obtained by subtracting the 20~K data. The insets show the raw scans at 1.5 and 20~K. 
        (a) In-plane $HH$ scan at $L=0$. The solid red line represents a Gaussian fit to the magnetic peak. 
        (b) Out-of-plane scan along the $L$ direction at fixed $H=K=1/3$, showing weak and broadly distributed magnetic scattering after background subtraction. 
        (c) Fit of the NPD data collected at 3~K using the layer-disordered $120^\circ$ magnetic structure model. 
        Black symbols represent the experimental data, while the orange, green, and red lines show the calculated nuclear, magnetic, and total intensities, respectively.
        The dashed gray line represents the background. 
        The inset highlights the asymmetric magnetic scattering profile at (1/3, 1/3, 0) around $Q$ = 0.77 \AA$^{-1}$ and (2/3, 2/3, 0) around $Q$ = 1.52 \AA$^{-1}$.
        The blue horizontal segment indicates the FWHM of the nearby nuclear (0, 0, 3) reflection.
        (d) Illustration of the layer-disordered $120^\circ$ magnetic structure model, stretched along the $c$ axis for clarity. Here, $\boldsymbol{m}_i$ denotes the magnetic moment in layer $i$, and $\phi_i$ represents the orientation angle of the reference spin in layer $i$ relative to the $a$ axis. }
	\label{Fig:Neu}
\end{figure*}

Taken together, the wTF and ZF \muSR results identify the anomaly at $T\rm_N\sim6$ K as a magnetic ordering transition accompanied by the development of spontaneous quasi-static internal fields.
Meanwhile, the increase of $V\rm_{mag}$ and the deviation of $B\rm_{TF}$ below $T\rm_{h,1}\sim7$ K suggest that magnetic correlations begin to develop above the onset of magnetic order, consistent with the broad thermodynamic anomalies observed in the specific heat and magnetic susceptibility.

\noindent{\bf{Single-crystal neutron diffraction}}

To further elucidate the nature and dimensionality of the magnetic ordering below $T_{\mathrm{N}}$ = 6.2~K, we perform low-temperature single-crystal neutron diffraction measurements. The results reveal strongly two-dimensional magnetic correlations in \RNSO.
As shown in Fig.~\ref{Fig:Neu}(a), at 1.5~K, magnetic scattering emerges at $\mathbf{k}=(1/3,1/3,0)$, indicating the development of a well-defined three-sublattice magnetic modulation within the triangular layers. 
After subtracting the background measured at 20~K, the in-plane $HH$ scan at $L=0$ reveals a sharp magnetic Bragg peak centered at $H=1/3$. The resulting peak is well described by a Gaussian profile, with a full width at half maximum (FWHM) of $0.077(6)$ r.l.u. (reciprocal lattice unit), revealing well-defined three-sublattice magnetic correlations within the $ab$ plane.

In sharp contrast, the scan along the $L$ direction at fixed $H$ = $K$ = 1/3 exhibits only weak, broadly distributed diffuse magnetic scattering at 1.5~K [Fig.~\ref{Fig:Neu}(b)]. After subtracting the background measured at 20~K, no distinct magnetic peak can be resolved within the measured $L$ range. This broad scattering profile suggests a short interlayer magnetic correlation length, although its precise value cannot be determined from this measurement.

\noindent{\bf{Neutron powder diffraction}}

Neutron powder diffraction (NPD) data collected at 3~K reveal a broadened magnetic peak centered at $Q$ = 0.77 \AA$^{-1}$ [Fig.~\ref{Fig:Neu}(c)], which can be indexed with the propagation vector $\bf{k}$ = $(1/3, 1/3, 0)$, consistent with the single-crystal diffraction results. The broadening of the magnetic reflection, together with the strongly anisotropic magnetic scattering observed in the single-crystal measurements, points to a quasi-2D magnetic state in \RNSO. In particular, the absence of well-defined interlayer magnetic correlations raises the possibility that the magnetic order within individual triangular layers is not coherently correlated along the $c$ axis.

A recent inelastic neutron scattering study of the isostructural compound $\mathrm{K_2Ni(SeO_3)_2}$, which also exhibits quasi-2D magnetic correlations, reported spin excitations consistent with an in-plane $120^{\circ}$ magnetic structure \cite{Kim2026KNSO212INS}.
Motivated by this result, we examined whether a similar magnetic configuration could describe the magnetic ground state of \RNSO. 

As presented in the SM, Rietveld refinements using the symmetry-allowed 3D magnetic structures, including the in-plane $120^\circ$ configuration with coherent interlayer stacking, fail to satisfactorily reproduce the observed magnetic diffraction intensities around $Q$ = 0.77 \AA$^{-1}$ (Fig.~\ref{Fig:S2-4figs}). 
This indicates that conventional 3D long-range magnetic order cannot adequately describe the experimental results.

To account for the observed magnetic scattering, we consider a layer-disordered $120^{\circ}$ magnetic structure in which each triangular layer retains a 2D in-plane $120^\circ$ spin configuration, while its overall orientation can rotate independently about the $c$ axis.
The orientation of a reference spin in layer $j$ relative to the $a$ axis is described by an angle $\phi_j$.
This configuration is consistent with the weak easy-plane anisotropy and the in-plane magnetic ordering vector observed in \RNSO.
Such an in-plane $120^\circ$ configuration is a well-established magnetic state in TLAFs and has been extensively studied using many-body approaches \cite{Bieri2012,Zhu2018_TLAFPhaseDiagram}. The corresponding layer-disordered magnetic structure is schematically illustrated in Fig.~\ref{Fig:Neu}(d), highlighting the distinct spin orientations of different triangular layers.

For completely uncorrelated magnetic stacking, the phase factors associated with different layers satisfy
\begin{equation}
    \left\langle e^{-i\sigma(\phi_i-\phi_j)}\right\rangle = \delta_{ij},
\end{equation}
where $\delta_{ij}$ is Kronecker delta and $\sigma$ = $\pm$1 labels the different magnetic satellites around the reciprocal-lattice vectors (details in SM \cite{SM}).
This condition eliminates interference between different layers, resulting in magnetic scattering distributed continuously along the $(0,0,L)$ direction at the allowed in-plane $(H,K)$ positions (see Eq.~\ref{EqSP:CrystalInt} in SM \cite{SM}) consistent with the single-crystal diffraction results.
After powder averaging, the resulting magnetic diffraction intensity per Ni$^{2+}$ ion is given by 
\begin{equation}
\begin{aligned}
I_{\mathrm{pow}}(Q)
&=p_m^2|f(Q)|^2 M^2
\frac{\pi}{\sqrt{3}a^2}\\
&\quad\times\sum_i
\frac{\Theta(Q-\kappa_i)\left(2-\kappa_i^2/Q^2\right)}
{Q\sqrt{Q^2-\kappa_i^2}},
\end{aligned}
\label{Eq:PowderInt}
\end{equation}
where $a$ is the in-plane lattice constant, $f(Q)$ is the magnetic form factor of \Niion, $p_m$ is the magnetic scattering length, and $\kappa_i$ denotes the magnitude of the $i$th allowed in-plane magnetic wavevector.
The Heaviside function $\Theta(Q-\kappa_i)$ restricts the intensity to be zero when $Q$ \textless $\kappa_i$.
Here, $Q$ is the magnitude of scattering vector and $M$ is the value of magnetic moment.
The resulting powder-averaged profile exhibits a characteristic asymmetric shape, with a sharp onset at $Q=\kappa_i$ followed by an extended tail toward higher $Q$.

The NPD data collected at 3~K were fitted using Eq.~\ref{Eq:PowderInt}, convoluted with a Gaussian instrumental resolution function and combined with the calculated nuclear intensities.
The Gaussian width of the magnetic scatterings was fixed to that of the nearby nuclear $(0,0,3)$ reflection, leaving $M$ as the only free parameter governing the magnetic intensities.
As shown in Fig.~\ref{Fig:Neu}(c), the model reproduces the observed asymmetric magnetic peaks at (1/3, 1/3, 0) and (2/3, 2/3, 0) remarkably well without tuning any peak shape parameter.
The refined ordered moment of $M=2.2(3)~\mu_{\mathrm{B}}$/Ni$^{2+}$ is consistent with the spin-only value of $2.0~\mu_{\mathrm{B}}$ expected for an $S=1$ system with $g\approx2$.

These results are consistent with a layer-disordered 2D magnetic state in \RNSO, characterized by well-defined $120^\circ$ order with vanishing interlayer coherence. 
This pronounced 2D magnetism is realized in a 3D crystal structure, without requiring crystallographic site mixing, as reported in other TLAFs \cite{TMGO_Cava_2018,Dun2021}, or stacking faults commonly discussed in van der Waals magnets \cite{NiGa2S4_Science,NiGa2S4_DisorderPRB}.\\

\noindent{\bf{Conclusion}}\\
In summary, our study reveals an unconventional 2D magnetic ordering in the spin-1 TLAF \RNSO, where robust in-plane magnetic order coexists with vanishing interlayer coherence. 
The separation between the development of short-range spin correlations and the onset of magnetic order highlights the distinct roles of intralayer interactions and interlayer coupling in establishing magnetic states in frustrated systems. 
In contrast to the isostructural K$_2$Ni(SeO$_3$)$_2$, where weak interlayer coupling is sufficient to stabilize coherent magnetic order, the enlarged interlayer spacing in \RNSO is associated with a further suppression of interlayer correlations. 
This comparison underscores the sensitivity of magnetic dimensionality to interlayer coupling, even in structurally similar spin-1 triangular-lattice systems.

More broadly, the realization of layer-disordered 2D magnetic order in a crystallographically 3D lattice provides an opportunity to investigate how magnetic coherence evolves as interlayer coupling is tuned. Future studies including inelastic neutron scattering and chemical doping could clarify the nature of the low-energy excitations and explore the evolution from layer-disordered magnetism toward coherent 3D magnetic order. Such investigations may provide new insights into the role of dimensionality in shaping the magnetic ground states of frustrated quantum magnets.\\

\noindent{\bf{Note added}}\\
Upon completing this manuscript, we became aware of a concurrent study on \RNSO  by Gui \textit{et al.} \cite{2026arXiv261021154G}, which reports comprehensive magnetic and thermodynamic characterizations, with particular emphasis on its high-field magnetic phase diagram and field-induced transitions.\\

\noindent{\bf{Methods}}\\
\textbf{Sample Synthesis}. 
High-quality single crystals of \RNSO were synthesized using the solid-state reaction method. The starting materials, Rb$_2$CO$_3$ ($\ge$ 99.8\%), NiO (99.99\%), and SeO$_2$ (99.99\%), were weighed in the appropriate molar ratios, with slight excesses of Rb$_2$CO$_3$ and SeO$_2$, and then thoroughly ground, loaded into an alumina crucible, and sealed in an evacuated quartz tube. The mixture was heated to 570~$^{\circ}$C and held for 1000~min, followed by slow cooling to 470~$^{\circ}$C at a rate of 2~$^{\circ}$C/min and subsequent furnace cooling to room temperature. The resulting product was washed with deionized water to remove residual flux, yielding yellow, plate-like single crystals with typical dimensions of $\sim$~3 × 3 × 1~mm$^3$. Polycrystalline samples were obtained by grinding the single crystals. \\

\textbf{X-ray Diffraction}. 
Powder and single-crystal X-ray diffraction (XRD) measurements were conducted using a Bruker D8 ADVANCE diffractometer with Cu K$\alpha$ radiation ($\lambda$ = 1.5406~Å). Rietveld refinement of the powder XRD data was carried out using the FullProf suite \cite{RODRIGUEZCARVAJAL199355}.
The single-crystal sample used for neutron diffraction experiment was 
oriented by X-ray Laue photography, as shown in Fig.~\ref{Fig:S1}.\\

\textbf{Magnetic and Specific Heat Measurements}. 
DC magnetic susceptibility and magnetization were measured on single crystals using a Quantum Design Magnetic Property Measurement System (MPMS), with the magnetic field applied either parallel to the \(ab\) plane or along the \(c\) axis. 
Magnetic susceptibility was measured under the ZFC protocol. 
The initial measurement covered 1.8 to 300~K at 0.1~T, while a separate low-temperature measurement was conducted from 1.8 to 20~K at 0.1, 1, 4, and 7~T.
Isothermal magnetization curves were collected at 1.8, 5, 10, and 15~K in magnetic fields up to 7~T.
Specific heat measurements were carried out using a Quantum Design Physical Property Measurement System (PPMS). 
The specific heat was measured from 1.8 to 20~K at 0, 1, 3, 5, and 7~T applied along the \(c\) axis, with the zero-field measurement extended up to 300~K.
\\

\textbf{Muon Spin Relaxation}. 
$\mu$SR experiments were performed using the General Purpose Surface-Muon Instrument (GPS) at Paul Scherrer Institute (PSI, Villigen, Switzerland) \cite{GPS}. 
Polycrystalline sample was wrapped in an aluminum foil and measured in a closed cycle refrigerator using longitudinal polarization geometry. 
The asymmetry spectra were analyzed using the musrfit package \cite{musrfit}.\\

\textbf{Neutron Diffraction}. 
Single-crystal neutron diffraction measurements were carried out using the thermal-neutron two-axis diffractometer D23 at Institut Laue-Langevin (ILL, Grenoble, France). A single crystal oriented by X-ray Laue diffraction was mounted on an aluminum sample holder using GE varnish. A total of 293 nuclear reflections were collected at 1.5~K with an incident neutron wavelength of $\lambda$ = 1.283~Å. Magnetic scattering around (1/3, 1/3, 0) was scanned at 1.5~K using $\lambda$ = 2.380~Å, along both the $(H, H, 0)$ and (1/3, 1/3, $L$) directions, with the corresponding measurements at 20~K serving as background references. 

Neutron powder diffraction (NPD) experiments were performed using the time-of-flight (TOF) diffractometer GPPD (General Purpose Powder Diffractometer, 31113.02.CSNS.GPPD) at the China Spallation Neutron Source (CSNS, Dongguan, China) \cite{CHEN2018370CSNS}. Approximately 1.2~g of powder samples were loaded into a Ti--Zr alloy container. Diffraction data were collected at 3 and 20~K, respectively.
The data collected at 20~K using the middle-angle detector bank around $2\theta = 90^{\circ}$ were used for structural refinement, while those collected at 3~K using the low-angle bank around $2\theta = 30^{\circ}$ were used to analyze the magnetic scattering.

Rietveld refinement of the nuclear reflections was performed using the FullProf suite \cite{RODRIGUEZCARVAJAL199355}. Symmetry analysis of the candidate magnetic structures was carried out using the BasIreps program implemented in FullProf.\\

\noindent{\bf{Data availability}}\\
The data that support the findings of this study are available from the corresponding author upon reasonable request.\\

\bibliographystyle{naturemag}
\bibliography{Ref}

$\,$\\
\textbf{Acknowledgements} \\
We acknowledge the financial support from the National Key Projects for Research and Development of China
(Grants No. 2023YFA1406003, 2022YFA1402703), the National Natural Science
Foundation of China (Grants No. 12574154, 12074023), the Fundamental Research Funds for the Central Universities in China, and the Large Scientific Facility Open Subject of Songshan Lake (Dongguan, Guangdong, Grant No. KFKT2022B05). This work is also supported by the Synergetic Extreme Condition User Facility (SECUF). We thank Xingye Lu for the help with the X-ray Laue diffraction experiment and the staff members of the General Purpose Powder
Diffractometer at the China Spallation Neutron Source
(CSNS) for providing technical support and assistance in data
collection and analysis.  Institut Laue-Langevin and  Paul Scherrer Institut are gratefully acknowledged for providing neutron and muon beam time through proposals 5-41-1294 and 20251279, respectively. 

$\,$\\
\textbf{Author contributions} \\
W.J. initiated this work. 
S.Z. prepared the samples and conducted the magnetic measurements. 
J.Z. and H.D. conducted the specific heat measurements. 
S.Z., J.G., W.L., and W.J. analyzed the thermodynamic data.
S.Z., T.P., C.S., E.R., K.S., F.S., L.H., and W.J. performed the neutron diffraction experiments. 
C.S. and W.J. derived the diffraction formulae of disordered models.
S.Z., C.S., T.P. and W.J. analyzed the neutron data. 
S.Z., C.S., T.H., and H.L. performed the $\mu$SR experiments. 
C.S. and W.J. analyzed the $\mu$SR data. 
S.Z., C.S., and W.J. wrote the manuscript with input from all coauthors. 
W.L. and W.J. supervised the project.

$\,$\\
\textbf{Competing interests} \\
The authors declare no competing interests. 

$\,$\\
\textbf{Additional information} \\
\textbf{Supplementary Information} is available in the online version of the paper. \\
\noindent

%
\clearpage
\onecolumngrid

\setcounter{figure}{0}
\renewcommand{\thefigure}{S\arabic{figure}}
\renewcommand{\theHfigure}{S\arabic{figure}}

\setcounter{table}{0}
\renewcommand{\thetable}{S\arabic{table}}
\renewcommand{\theHtable}{S\arabic{table}}

\setcounter{equation}{0}
\renewcommand{\theequation}{S\arabic{equation}}
\renewcommand{\theHequation}{S\arabic{equation}}

\newcounter{smnote}
\newcommand{\smnote}[1]{\stepcounter{smnote}\section*{Note \thesmnote: #1}}

\begin{center}
	{\large Supplementary Materials for}
	
	$\,$\\
    \textbf{\large{Two-Dimensional Magnetic Order with Vanishing Interlayer Coherence in a Spin-1 Triangular-Lattice Antiferromagnet}}
	
\end{center}

\RepeatAuthorBlock

\smnote{Laue Diffraction}
\begin{figure}[H]
    \centering
	\includegraphics[width=10cm]{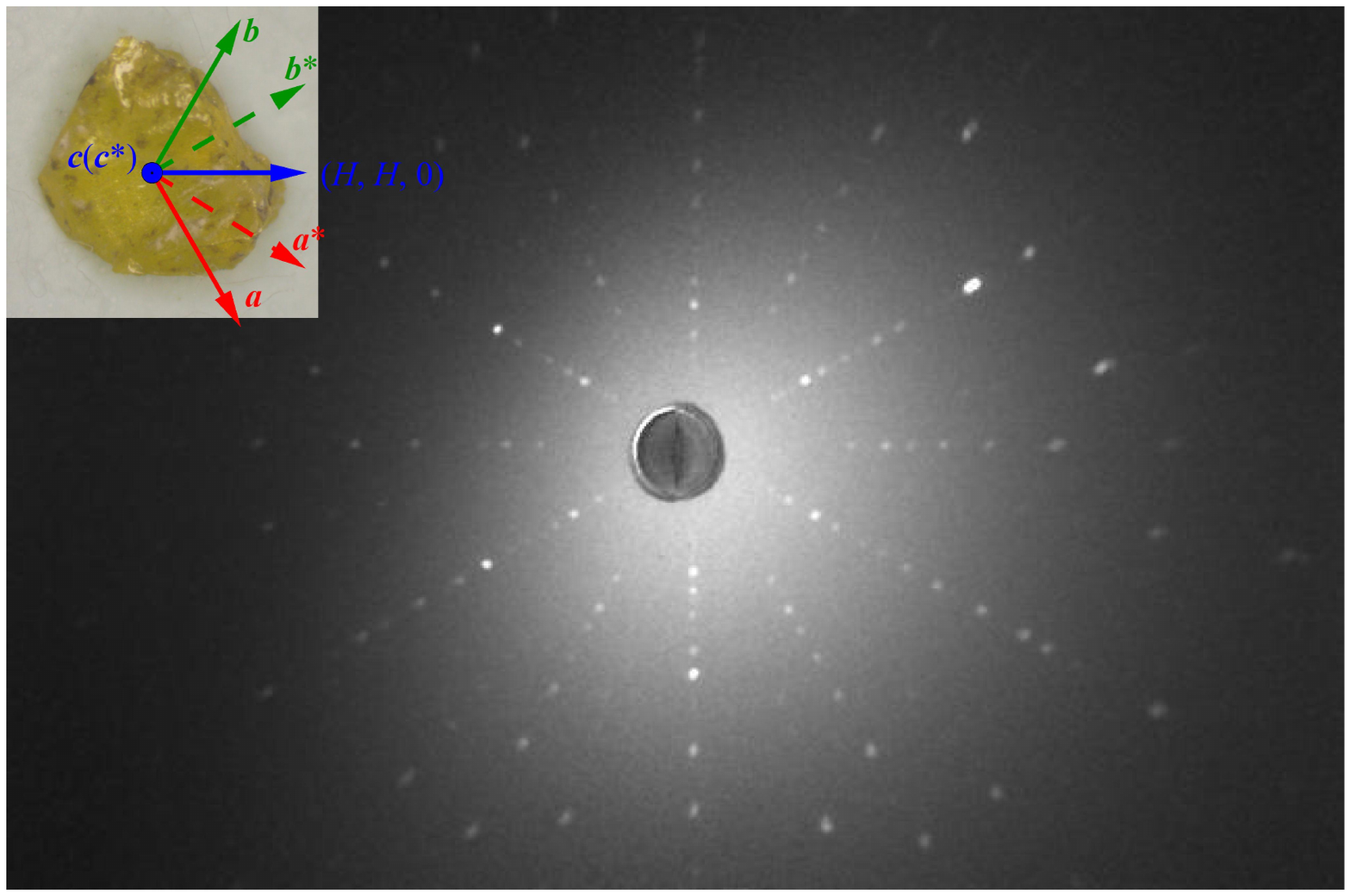}
	\renewcommand{\figurename}{\textbf{Fig.}}
	\caption{\textbf{X-ray Laue diffraction pattern of a \RNSO single crystal.}
		The inset shows a photograph of the single crystal used for the diffraction experiment, with the directions of the lattice vectors and reciprocal lattice vectors determined by Laue diffraction, as well as the ($H$, $H$, 0)  direction in reciprocal space, indicated.
	}
	\label{Fig:S1}
\end{figure}

\smnote{Structural Parameters}

\begin{table}[H]
    \centering
	\caption{\label{Table:Stru}
    Crystallographic and refinement data for Rb$_2$Ni(SeO$_3$)$_2$.}
	\begin{ruledtabular}
        \resizebox{17cm}{!}{%
		\begin{tabular}{lcc}
			\textbf{Formula} & \multicolumn{2}{c}{Rb$_2$Ni(SeO$_3$)$_2$} \\
			\textbf{Formula Weight (g/mol)} & \multicolumn{2}{c}{483.55} \\
			\textbf{Crystal System} & \multicolumn{2}{c}{Trigonal} \\
			\textbf{Space Group} & \multicolumn{2}{c}{$R\bar{3}m$ (No.~166)} \\
			\hline
			\textbf{Property} & \textbf{XRD} & \textbf{NPD} \\
			\hline
			$T$ (K) & 300 & 20 \\
			$\lambda$ (\AA{}) & 1.5406 & T.O.F. \\
			$a$ (\AA{}) & 5.5333(1) & 5.5182(1) \\
			$b$ (\AA{}) & 5.5333(1) & 5.5182(1) \\
			$c$ (\AA{}) & 19.3614(3) & 19.2447(5) \\
			$\alpha$ (deg) & 90 & 90 \\
			$\beta$ (deg) & 90 & 90 \\
			$\gamma$ (deg) & 120 & 120 \\
			$V$ (\AA{}$^3$) & 513.371(10) & 507.498(21) \\
			$Z$ & 3 & 3 \\
			Density (g$\cdot$cm$^{-3}$) & 4.693 & 4.746 \\
			$\chi^2$ (goodness of fit) & 2.23 & 3.76 \\
			\hline
			\multicolumn{2}{l}{\textbf{Reliability factors}} \\
			\hline
			$R_p$ & 0.0596 & 0.0240 \\
			$R_{wp}$ & 0.0773 & 0.0352 \\
			$R_{exp}$ & 0.0518 & 0.0182 \\
            \hline
			$R_{\mathrm{Bragg}}$ & 0.0713 & 0.0355 \\
		\end{tabular}
        }
	\end{ruledtabular}
\end{table}

\begin{table}[H]
    \centering
	\caption{\label{Table:AposiBaniso}
    Atomic positions and anisotropic displacement parameters of \RNSO obtained from refinement of single crystal neutron diffraction at 1.5~K. [Space group: $R\bar{3}m$, $a$ = $b$ = 5.5147~\AA{}, $c$ = 19.2109~\AA{}.]}
	\begin{ruledtabular}
		\resizebox{17cm}{!}{%
		\begin{tabular}{lccccccccccc}
			\multirow{2}{*}{\textbf{Atom}} & \multirow{2}{*}{\textbf{Wyckoff}} & \multicolumn{3}{c}{\textbf{Coordinates}} & \multirow{2}{*}{\textbf{Occ.}} & \multicolumn{6}{c}{\(\boldsymbol{\beta_{ij}}\) (\(10^{-3}\))} \\
			\cline{3-5} \cline{7-12}
			& & \(\boldsymbol{x/a}\) & \(\boldsymbol{y/b}\) & \(\boldsymbol{z/c}\) & & \(\boldsymbol{\beta_{11}}\) & \(\boldsymbol{\beta_{22}}\) & \(\boldsymbol{\beta_{33}}\) & \(\boldsymbol{\beta_{12}}\) & \(\boldsymbol{\beta_{13}}\) & \(\boldsymbol{\beta_{23}}\) \\
			\hline
			Rb & 6c  & 0          & 0          & 0.1947(2) & 0.16667 & 5.33(62) & 5.33(62) & 0.60(22) & 2.66(31) & 0 & 0 \\
			Ni & 3a  & 0          & 0          & 0         & 0.08333 & 3.43(60) & 3.43(60) & 0.53(22) & 1.71(30) & 0 & 0 \\
			Se & 6c  & 0          & 0          & 0.3656(1) & 0.16667 & 2.55(57) & 2.55(57) & 0.65(24) & 1.27(28) & 0 & 0 \\
			O  & 18h & 0.4942(1)  & 0.5058(1)  & 0.2639(1) & 0.50000 & 5.64(38) & 5.64(38) & 0.45(13) & 3.56(32) & \(-0.02(6)\) & \(0.02(6)\) \\
            \hline
            \multicolumn{12}{c}{\(R(F^2)\), \(R_w(F^2)\), \(R(F)\), \(\chi^2\): 0.0263, 0.0334, 0.0187, 13.1} \\
		\end{tabular}
        }
	\end{ruledtabular}
\end{table}

\smnote{Irreducible Representation Analysis and 3D Magnetic Structure Refinement}

For the magnetic propagation vector $\boldsymbol{k} = (1/3, 1/3, 0)$, irreducible representation (IR) analysis yields two symmetry-allowed IRs, $\Gamma_1$ and $\Gamma_2$  (Table~\ref{Table:Irreps}), for the crystal structure of \RNSO .

\begin{table}[H]
    \centering
    \caption{\label{Table:Irreps}
    Magnetic irreducible representations (Irreps) and their corresponding basis vectors for \RNSO.}
    \begin{ruledtabular}
        \begin{tabular}{cccc}
            \textbf{IRs} & $ \boldsymbol{\Psi_\nu}$ & \textbf{BASR} & \textbf{BASI} \\
            \hline
            $\Gamma_1$ & $\Psi_1$ & $(1,\, 1,\, 0)$ & $(0,\, 0,\, 0)$ \\
            \multirow{2}{*}{$\Gamma_2$} & $\Psi_1$ & $(1,\, -1,\, 0)$ & $(0,\, 0,\, 0)$ \\
            & $\Psi_2$ & $(0,\, 0,\, 1)$ & $(0,\, 0,\, 0)$ \\
        \end{tabular}
    \end{ruledtabular}
\end{table}

The magnetic structure derived from $\Gamma_1$ produces no magnetic intensity at the $(1/3, 1/3, 0)$ reflection, and was therefore excluded from further consideration. $\Gamma_2$ yields an in-plane collinear (U, D/2, D/2) magnetic structure [Fig.~\ref{Fig:S2-4figs}(a)], whereas the complex linear combination $i\Gamma_1 + \Gamma_2$ permits an in-plane $120^{\circ}$ spin configuration [Fig.~\ref{Fig:S2-4figs}(c)]. Rietveld refinements of the NPD data collected at 3~K were performed using these symmetry-allowed 3D magnetic structure models derived from $\Gamma_2$ and $i\Gamma_1 + \Gamma_2$, respectively [Fig.~\ref{Fig:S2-4figs}(b,d)]. Neither model satisfactorily reproduces the observed magnetic diffraction intensity around the (1/3,1/3,0) reflection. These results indicate that conventional 3D long-range magnetic order, with coherent magnetic stacking along the $c$ axis, cannot adequately account for the experimental NPD data.

\begin{figure}[H]
    \centering
	\includegraphics[width=14cm]{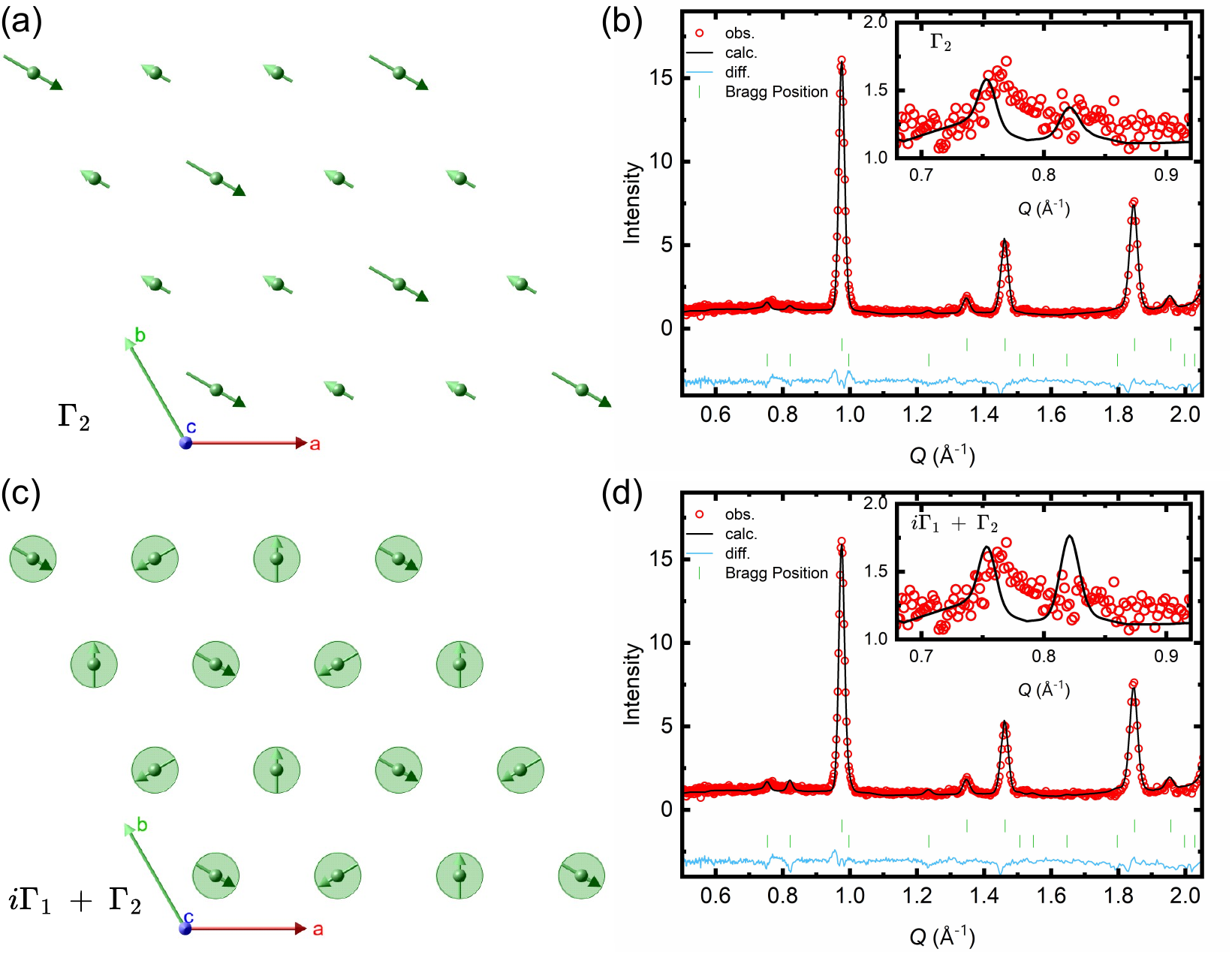}
	\renewcommand{\figurename}{\textbf{Fig.}}
	\caption{\textbf{Magnetic structures derived from irreducible representations (IRs) and the corresponding refinements.}
        For clarity, only one triangular layer in the $ab$ plane is shown for each 3D magnetic structure. Arrows indicate the magnetic moments of \Niion ions.
        (a) In-plane $(U,D/2,D/2)$ 3D magnetic structure obtained from $\Gamma_2$. 
        (b) Rietveld refinement of the neutron powder diffraction data at 3~K using the magnetic structure in (a). 
        (c) 3D In-plane $120^{\circ}$ magnetic structure obtained from the linear combination $i\Gamma_1+\Gamma_2$. 
        (d) Corresponding refinement using the magnetic structure in (c). 
        The insets in (b) and (d) highlight the $(1/3,1/3,0)$ magnetic reflection.
	}  
	\label{Fig:S2-4figs}
\end{figure}

\smnote{Profile of Layer-disordered Three-sublattice Order in Powder Diffraction}

The magnetic structure factor $\boldsymbol F(\boldsymbol Q)$ for a given magnetic structure of \RNSO is
\begin{equation}
\begin{aligned}
\boldsymbol F(\boldsymbol Q)
&=\sum_j\sum_{n,m}\boldsymbol M_{nmj}e^{-i\boldsymbol Q\cdot\boldsymbol r_{nmj}}\\
&=\sum_j e^{-2\pi i(Hx_j+Ky_j+Lz_j)}
\sum_{n,m}\boldsymbol M_{nmj}e^{-2\pi i(Hn+Km)}
\end{aligned}
\end{equation}
Here we omit the related prefactors and form factors and the scattering vector $\boldsymbol Q$ is expressed in reciprocal lattice unit $(H,K,L)$.
Each \Niion is labeled by $(n,m,j)$, where integers $(n,m)$ specify in-plane translations along the hexagonal basis vectors $\boldsymbol a$ and $\boldsymbol b$, and the integer $j$ labels the magnetic layer.
The position of $\boldsymbol M_{nmj}$ is $\boldsymbol r_{nmj}=(n+x_j)\boldsymbol a+(m+y_j)\boldsymbol b+z_j\boldsymbol c$ where $(x_j,y_j,z_j)$ denotes the origin of layer $j$ in
fractional coordinates.

Using the magnetic in-plane translation symmetry along the $(2,1,0)$ and $(1,2,0)$ directions, $\boldsymbol F(\boldsymbol Q)$ reduces to:
\begin{equation}
\boldsymbol F(\boldsymbol Q)=\Gamma_{ab}(H,K)
\sum_j e^{-2\pi i(Hx_j+Ky_j+Lz_j)}\boldsymbol A_j(H,K)
\end{equation}
where the sum over infinite in-plane translation is
\begin{equation}
\begin{aligned}
\Gamma_{ab}(H,K)
&=\left[\sum_{p}e^{-2\pi ip(2H+K)}\right]
\left[\sum_{q}e^{-2\pi iq(H+2K)}\right]
\end{aligned}
\end{equation}
This constrains the scattering vectors as
$2H+K\in\mathbb Z$ and $H+2K\in\mathbb Z$.

The sum within the magnetic unit cell is
\begin{equation}
\boldsymbol A_j(H,K)
=\boldsymbol M_{00j}
+\boldsymbol M_{11j}e^{-2\pi i(H+K)}
+\boldsymbol M_{22j}e^{-4\pi i(H+K)}
\end{equation}

For an `in-plane 120$^{\circ}$ order', the magnetic moment at $(n,m)$ site within $j$ layer is:
\begin{equation}
\begin{aligned}
\boldsymbol M_{nmj}
&=M\left(\cos\theta_{nmj},\sin\theta_{nmj},0\right)\\
\theta_{nmj}
&=\phi_j-\frac{2\pi}{3}(n+m)
\end{aligned}
\end{equation}
The moment components are expressed in a right-handed Cartesian coordinate system with
$\hat{\boldsymbol x}\parallel\boldsymbol a$ and $\hat{\boldsymbol z}\parallel\boldsymbol c$.
Here nearest-neighbor moments within one layer differ by a 120$^{\circ}$ rotation about the $c$ axis.

For this structure and non-vanishing scattering positions selected by $\Gamma_{ab}$, $\boldsymbol A_j(H,K)$ can be simplified to
\begin{equation}
\boldsymbol A_j\left(h+\frac{\sigma}{3},k+\frac{\sigma}{3}\right)
=\frac{3M}{2}e^{-i\sigma\phi_j}
(\hat{\boldsymbol x}+i\sigma\hat{\boldsymbol y})
\end{equation}
where $(H,K)=(h+\sigma/3,k+\sigma/3)$ with $h$, $k$ being integers and $\sigma=\pm1$ referring to different satellites.
This quantity also restricts the $\boldsymbol F(\boldsymbol Q)$ to be zero for integer H and K, even though they are allowed by $\Gamma_{ab}(H,K)$.

These results simplify the magnetic structure factor $\boldsymbol F(\boldsymbol Q)$ at $Q_\sigma$ to
\begin{equation}
\begin{aligned}
\boldsymbol F(\boldsymbol Q_\sigma)
&=N_{ab}\frac{3M}{2}
(\hat{\boldsymbol x}+i\sigma\hat{\boldsymbol y})
\sum_j e^{-i\sigma\phi_j}e^{-2\pi i(Hx_j+Ky_j+Lz_j)}
\end{aligned}
\end{equation}
where $N_{ab}$ is the number of magnetic unit cells involved in the sum.

For unpolarized neutron diffraction, the intensity is determined by the squared modulus of the magnetic structure factor perpendicular to $\boldsymbol Q$.
In the main text, we considered a fully disordered arrangement of layer rotations with uncorrelated $\phi_j$, satisfying
\begin{equation}
\left\langle e^{-i\sigma(\phi_i-\phi_j)}\right\rangle
=\delta_{ij}
\end{equation}
Consequently, the intensity only contains contributions from the same layer and can be further simplified as
\begin{equation}
\begin{aligned}
I(\boldsymbol Q_\sigma)
&=\left\langle
|\boldsymbol F(\boldsymbol Q_\sigma)|^2
-\left|\boldsymbol F(\boldsymbol Q_\sigma)\cdot\hat{\boldsymbol Q}\right|^2
\right\rangle\\
&=\frac{9M^2}{4}
\left(N_{ab}\right)^2N_z
\left(1+\frac{Q_c^2}{Q^2}\right)
\end{aligned}
\end{equation}
where $N_z$ is the number of magnetic layers,
$\hat{\boldsymbol Q}=\boldsymbol Q/Q$, and
$Q_c=\boldsymbol Q\cdot\hat{\boldsymbol z}$.

This equation indicates the intensities are distributed at the allowed in-plane satellite positions, extending along the $(0,0,L)$ direction, as was observed in our single-crystal neutron diffraction experiments.
Rewriting the intensity using delta function, we have
\begin{equation}
\frac{ I(\boldsymbol Q)}{N}
=\frac{2\pi^2}{\sqrt{3}a^2}M^2
\left(1+\frac{Q_c^2}{Q^2}\right)
\sum_{h,k,\sigma}
\delta^{(2)}
\left(\boldsymbol Q_{ab}-\boldsymbol\kappa_{hk\sigma}\right)
\label{EqSP:CrystalInt}
\end{equation}
where $N$ is the total number of magnetic ions, and $
\boldsymbol\kappa_{hk\sigma}
=\left(h+\frac{\sigma}{3}\right)\boldsymbol a^*
+\left(k+\frac{\sigma}{3}\right)\boldsymbol b^*$.

The powder diffraction intensity is then obtained by averaging in reciprocal space over the sphere with radius of $Q=|\boldsymbol Q|$.
Adding the magnetic form factor and other prefactors, the scattering intensity is
\begin{equation}
I_{\mathrm{pow}}(Q)
=\frac{p_m^2|f(Q)|^2}{4\pi N}
\int_{\hat{n}}I (Q\hat{\boldsymbol n})\,d\Omega,
\end{equation}
where $p_m$ is the magnetic scattering length and $f(Q)$ is the magnetic form factor.
With Eq.~\ref{EqSP:CrystalInt}, we reach
\begin{equation}
I_{\mathrm{pow}}(Q)
=p_m^2|f(Q)|^2 M^2 
\frac{\pi}{\sqrt{3}a^2}
\sum_i
\frac{\Theta(Q-\kappa_i)\left(2-\kappa_i^2/Q^2\right)}
{Q\sqrt{Q^2-\kappa_i^2}}
\label{EqSP:PowderInt}
\end{equation}
where $\Theta(Q-\kappa_i)$ is the step function and the sum covers all in-plane scattering positions satisfying $\kappa_i < Q$.

\end{document}